%% file: spin_orbit.tex
\documentclass[twocolumn]{aastex7} %

\input{definitions.tex}
\newcommand{\nstars}[0]{231}
\newcommand{\UH}[0]{Institute for Astronomy, University of Hawai`i, 2680 Woodlawn Drive, Honolulu, HI 96822, USA}

\newcommand{\USYD}[0]{Sydney Institute for Astronomy (SIfA), School of Physics, University of Sydney, NSW 2006, Australia}
\newcommand{\IFAA}[0]{Institute for Frontiers in Astronomy and Astrophysics, Beijing Normal University, Beijing 102206, China}
\newcommand{\BNU}[0]{School of Physics and Astronomy, Beijing Normal University, Beijing 100875, People's Republic of China}
\newcommand{\UHearth}{Department of Earth Sciences, University of Hawai‘i at Man\=oa, 1680 East-West Road, Honolulu, HI 96822, USA}

\begin{document}
\begin{CJK}{UTF8}{gbsn}

% \title{Stellar Spin--Orbit Misalignments are More Likely in Long-Period and High-Eccentricity Binaries}
% \title{Stellar Spin--Orbit Misalignments are More Common in Long-Period and High-Eccentricity Binaries}
\title{Stellar Spin--Orbit Misalignments are More Common in Long-Period and High-Eccentricity Binaries: Results from Kepler Red Giant Asteroseismology and Gaia DR4}
% \title{Aligned at Low Eccentricity, Random at High: Two Populations of Spin--Orbit Angles in Red-giant Binaries Revealed by Asteroseismology and Gaia}
% \title{Aligned or Random: Two Populations of Spin--Orbit Angles in 124 Red-giant Binaries from Kepler Asteroseismology and Gaia DR4}
% \title{Red-giant Cores Remember the Orbit: Asteroseismic Spin--Orbit Alignment in Gaia DR4 Binaries}
% \title{Eccentricity Decides Spin--Orbit Alignment: Asteroseismology of 124 Red Giants with Gaia DR4 Astrometric Orbits}

\author[orcid=0000-0003-3020-4437]{Yaguang Li (李亚光)}
\affiliation{\UH}\email[show]{yaguangl@hawaii.edu}

\author[orcid=0000-0001-8832-4488]{Daniel Huber}
\affiliation{\UH}\email{dhuber@hawaii.edu} 

\author[orcid=0000-0001-5222-4661]{Timothy R. Bedding}
\affiliation{\USYD}\email{tim.bedding@sydney.edu.au}

\author[orcid=0000-0003-2232-7664]{Michael C. Liu}
\affiliation{\UH}\email{mliu@ifa.hawaii.edu}

\author[orcid=0000-0003-3244-5357]{Daniel Hey}
\affiliation{\UH}\email{dhey@hawaii.edu}

\author[orcid=0000-0002-8958-0683]{Fei Dai (戴飞)}
\affiliation{\UH}\email{fdai@hawaii.edu}

\author[orcid=0000-0002-4284-8638]{Jennifer van Saders}
\affiliation{\UH}\email{jlvs@hawaii.edu}

\author[0009-0009-3641-4137]{Ian Berry}
\affiliation{\UH}\email{ianberry@hawaii.edu}

\author[orcid=0000-0001-5737-1687, sname='Harada']{Caleb K.\ Harada}
\affiliation{\UH}\affiliation{\UHearth}\email{ckharada@hawaii.edu}

\author[0000-0001-6396-2563]{Tanda Li (李坦达)}
\affiliation{\IFAA}\affiliation{\BNU}\email{litanda@bnu.edu.cn}

\begin{abstract}
Stellar spin--orbit obliquity encodes information about the formation and evolution of the system. Previous studies have primarily focused on close-in substellar companions measured via the Rossiter--McLaughlin effect, or on statistical measurements of spin--orbit alignment in binary systems using rotational line broadening. 
Here, we combine stellar core spin inclinations inferred from Kepler red giant g-mode asteroseismology with orbital inclinations obtained from Gaia DR4 for a total of \nstars{} individual systems. The difference between these two inclinations provides a lower limit on the true obliquity (because both inclinations are measured relative to the line of sight).
We find that close binaries with orbital periods below 300~d are generally aligned, whereas longer-period binaries exhibit a clear dependence of spin--orbit alignment on orbital eccentricity: systems with low eccentricities ($e<0.4$) are mostly aligned, and those with higher eccentricities tend to be misaligned.
These two populations are consistent with two distinct binary formation mechanisms: fragmentation of a common circumstellar disk produces preferentially aligned, low-eccentricity systems, while core fragmentation gives rise to misaligned, eccentric systems. Our findings further suggest that the spin orientations of red giant cores largely retain a memory of their primordial orientations, without being substantially altered during subsequent stellar evolution.
\end{abstract}


%%%%%%%%%%%%%%%%%%%%%%%%%%%%%%%%%%%%%%%%%%%%%%%%%%

%%%%%%%%%%%%%%%%% BODY OF PAPER %%%%%%%%%%%%%%%%%%

\section{Introduction}\label{sec:intro}

\begin{figure}
\centering
\includegraphics[width=\columnwidth]{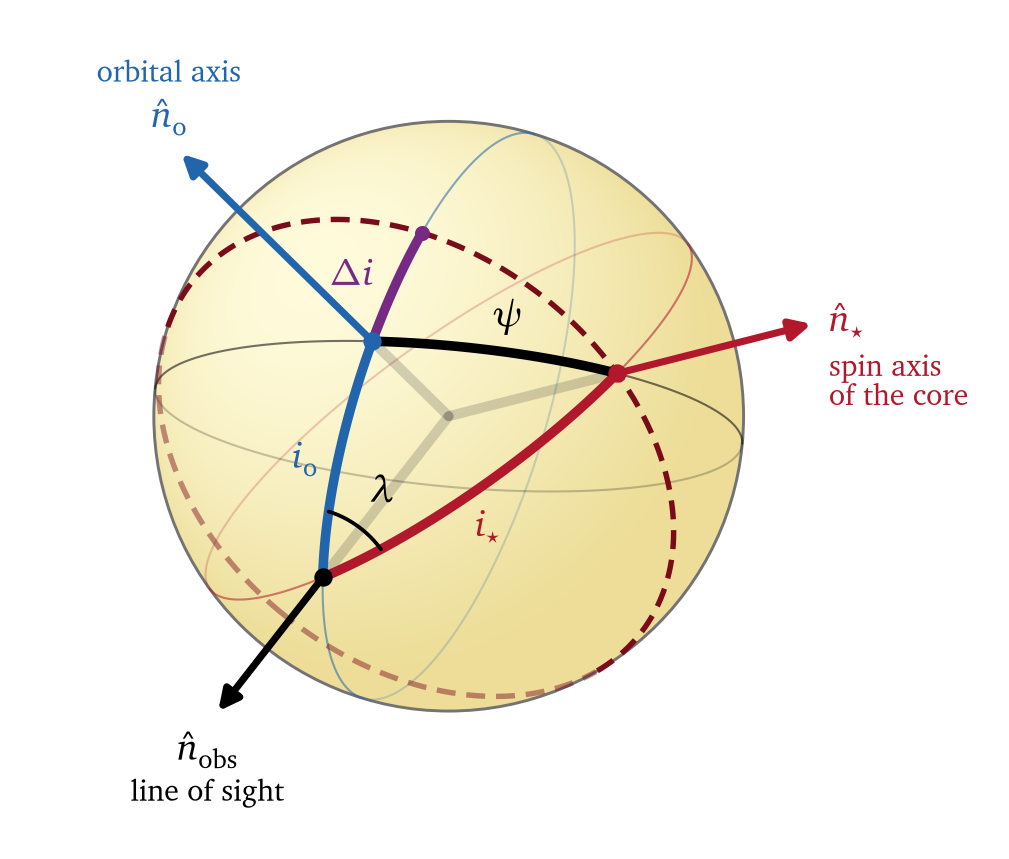}
\caption{Geometry for the orientation of the stellar core spin and orbital axes, drawn on a sphere centered on the star. The stellar core inclination (\ispin{}), the orbital inclination (\iorb{}), and the obliquity ($\psi$) are the sides of a spherical triangle. The projected obliquity $\lambda$ is the angle between the two axes seen on the sky plane. Since asteroseismology measures \ispin{} and not $\lambda$, the spin axis can lie anywhere on the dashed circle (a small circle around the line of sight). The shortest arc from the orbital axis to that circle is $\dinc = |\ispin - \iorb|$, and thus a lower limit on $\psi$. }
\label{fig:geometry}
\end{figure}

Stellar obliquity, the angle between a star's spin axis and the orbital angular momentum vector of its companion, is a key diagnostic for probing star and planet formation theories. For example, companions formed through fragmentation of dense molecular cloud cores, typically at wide separations, produce random (isotropic) orientations, while those formed through fragmentation of a circumstellar disk are expected to born with aligned spins and orbits \citep{Offner_2023_ppvii}. Later in the evolution, the obliquity can also be modified by dynamical processes involving tides and secular perturbations \citep{Albrecht_2022_review}. The measured obliquity thus encodes rich information about the formation and evolution of the system. 
%For a schematics of the gemoetry, see Figure~\ref{fig:geometry}.

Constraining the true obliquity ($\psi$) requires measurements of the line-of-sight spin-axis inclination (\ispin), the orbital inclination (\iorb), and sky-projected obliquity ($\lambda$):
\begin{equation}
    \cos\psi = \cos\ispin \cos\iorb + \sin\ispin \sin\iorb \cos \lambda.
\end{equation}
See Figure~\ref{fig:geometry} for an illustration of the geometry. Sky-projected obliquity measurements are frequently obtained via the Rossiter--McLaughlin effect, which preferentially probes close-in eclipsing companions \citep{Sybilski_2018_rm}. However, the obliquities of these systems may have been substantially modified by tidal interactions and thus may not reflect their formation histories. Indeed, hot Jupiters are found to be aligned around cool stars but exhibit a broad range of obliquities around hot stars, suggesting that the efficiency of tidal dissipation depends strongly on the presence of a stellar outer convective envelope \citep{Winn_2010_hot, Albrecht_2012_obliquities}. On the other hand, close-in eclipsing brown dwarf and stellar companions are found to be predominantly aligned irrespective of stellar types \citep{Sybilski_2018_rm,Giacalone_2024_bd,Carmichael_2026_bd,Vowell_2026_hip33609}. 

% \citep{Marcussen_2022_banana}.

For systems with wider orbits, stellar obliquities have been constrained statistically using projected stellar rotational velocities, \vsini{}, which provide estimates of the line-of-sight inclination. 
If stellar spins and orbits are aligned, stars in edge-on orbits are expected to exhibit systematically larger \vsini{} than those stars in face-on orbits. This principle has been exploited by \citet{Marcussen_2024_banana} and \citet{Smith_2024_binaries}, who found the mean obliquity is close to zero for near-circular orbits, and rises sharply for eccentric orbits. \citet{Smith_2024_binaries} further identified two populations characterized by their spin-orbit alignment, and associated them with the disk- and core-fragmentation formation mechanisms, respectively. A similar trend with eccentricity has also been observed for substellar companions, including cold Jupiters and brown dwarfs \citep{Bowler_2023_rotation, Biddle_2026_cold}. On the other hand, similar measurements for young gas-giant planets on wide orbits have been found to show preferential alignment \citep{Sepulveda_2024_hip654,Wangxy_2026_obl}.

Different eccentricities are also expected in different formation pathways.  In the disk-fragmentation picture, most pairs form with circular orbits, while accretion from a circumbinary disk could drive the pairs toward an equilibrium eccentricity of $e \approx 0.4$--$0.5$ \citep{Zrake_2021_eccentricity, DOrazio_2021_eccentricity, Siwek_2023_eccentricity}. Cloud core fragmentation produces companions with a broad range of eccentricities including $e > 0.5$.  

These studies of wide systems relying on \vsini{} measurements are preferentially sensitive to fast rotators and less evolved main-sequence stars. Asteroseismology provides a way to measure the stellar spin inclinations for evolved stars. Stellar rotation lifts the degeneracy of non-radial oscillation modes, giving rise to multiplets with relative heights depending on the inclination in the oscillation power spectrum \citep{Gizon_2003_determine}. This technique has been applied to Kepler planet hosts \citep{Huber_2013_kepler56, Chaplin_2013_kepler, Campante_2016_obliquities} and a few stellar binaries \citep{Beck_2014_heartbeat, Kuszlewicz_2019_koi3890, Ball_2023_binaries}. 
Although the surfaces of post-main sequence stars rotate slowly, their cores retain relatively rapid rotation, with periods on the order of 15~d, making their rotational splittings resolvable in sufficiently long observations \citep{Beck_2012_rg,Mosser_2012_rg,Gehan_2018_rgb,Lig_2024_rgb}. These stars also exhibit mixed modes that behave as gravity modes in the core and pressure modes in the envelope. Owing to the abundance of gravity-dominated mixed modes, asteroseismic inclination measurements primarily probe the orientation of the stellar core, although the core and envelope inclinations can be independently constrained in some cases \citep{Ong_2025_misalign}. 

Measurements of core inclinations, in particular for stars on the red-giant branch (RGB), are powerful probes of stellar obliquities when combined with orbital inclinations probed from astrometry. Gaia DR4 \citep{Gaiacollaboration_2026_dr4} has provided more than 3.6 million astrometric orbits. In this paper, we combine these two inclination measurements for a sample of \nstars{} first-ascent red giants with orbital periods of 40--3500\,d. To our knowledge, this constitutes the first statistical sample of stellar binaries with individual constraints on spin--orbit angles at these orbital separations.

\begin{figure}
\centering
\includegraphics[width=\columnwidth]{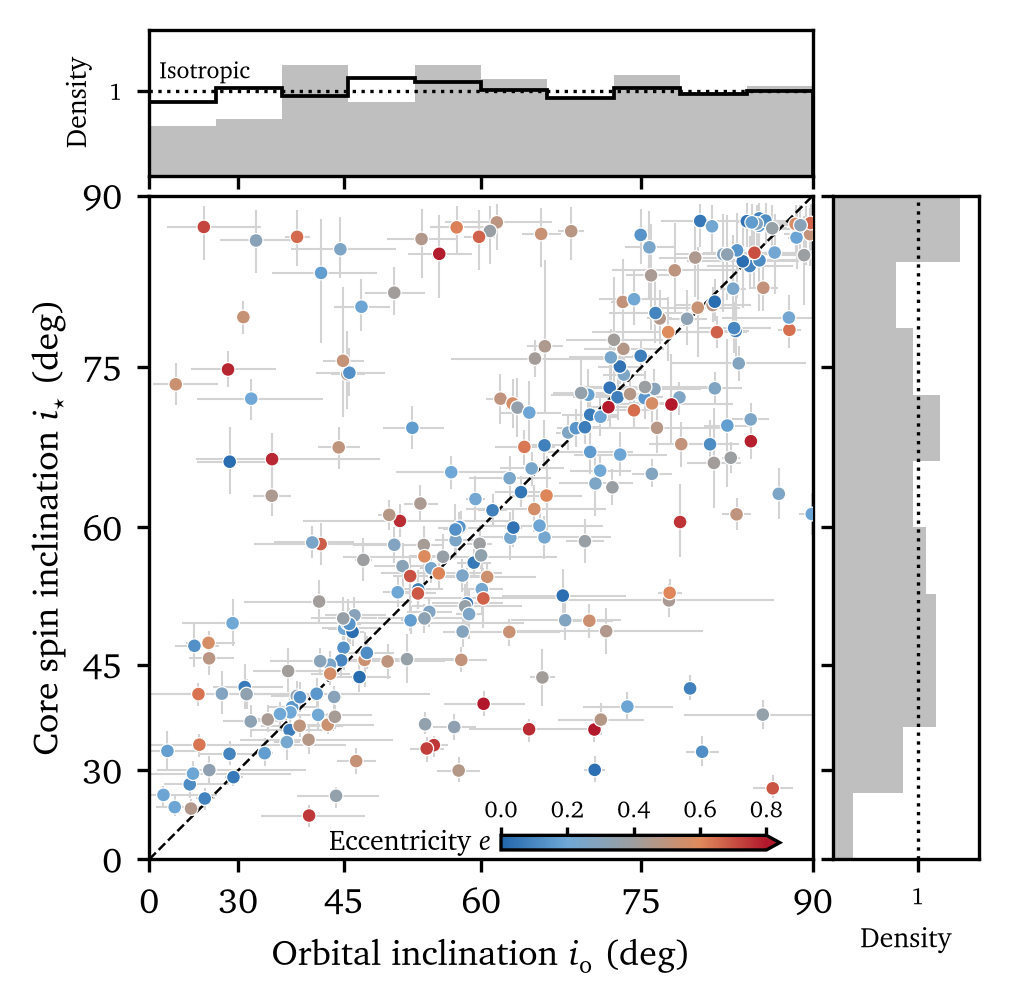}
\caption{Stellar core spin inclination \ispin{} vs. orbital inclination \iorb{}. The dashed line marks the 1:1 relation. The top and right panels show the histograms of \iorb{} and \ispin{}, respectively. The dotted lines show the expected isotropic distributions. Both axes are plotted on a scale that is uniform in $\cos i$, so that isotropic distributions appear flat. The thick black lines show the distributions of all Kepler red giants with companions detected in Gaia DR4. The deficit at small \ispin{} arises from an asteroseismic detection bias: the visibility of the rotationally split $m=\pm1$ components decrease toward low \ispin{}, making reliable inclination measurements difficult.}
\label{fig:inc}
\end{figure}

\section{Data and methods}\label{sec:data}

\subsection{Sample, orbital inclination, and spin inclination}\label{subsec:sample}

We compiled a sample of Kepler red giants from several Kepler catalogs \citep{Berger_2020_gaia,Yuj_2018_rg,Yuj_2020_lpv1,Pinsonneault_2025_apokasc,Colman_2022_iris} and cross-matched it with the Gaia DR4 non-single star catalogs, \texttt{NssTwoBodyOrbit} and \texttt{NssTwoBodyOrbitSupp} \citep{Arenou_2026_dr4,Gaiacollaboration_2026_dr4}. We applied the following selection criteria to the Gaia orbital solutions:
\begin{enumerate}
    \item We retained solutions with types \texttt{Orbital} and \texttt{AstroSpectroSB1}, both of which provide orbital inclinations. 
    \item We excluded solutions flagged in DR4 marks as poorly constrained
   (\texttt{OrbitalPoorlyConstrained}) or alternative solutions (\texttt{OrbitalAlternative}). 
    \item For stars with more than one two-body orbital solution, we
    excluded those for which the ratio of the longest to the shortest
    orbital period exceeded 1.10.
    \item We excluded stars listed in the \texttt{NssMultipleOrbits}
    table to confine our sample to binary systems only.
    \item For stars with only \texttt{Orbital} solutions, we excluded
    those with orbital periods within 20\,d of one year, owing to the
    potential degeneracy between orbital motion and parallax.
    \item To remove potentially unreliable astrometric orbital solutions, we excluded stars with an \texttt{Orbital} solution for which
    the radial velocity semi-amplitude measured from the Gaia RV time
    series was less than half that predicted by the astrometric orbit
    and differed from the predicted value by more than $3\sigma$. 
\end{enumerate}

For these stars, we re-analysed the oscillation power spectra computed from the SPOC PDCSAP light curves following standard pre-processing. Using the \texttt{soloist} code, we first modeled the granulation background \citep{Kallinger_2014_gran}, followed by the radial and quadrupole modes represented by Lorentzian profiles centered on frequencies predicted by the asymptotic p-mode relation \citep{Tassoul_1980_asymptotic,Mosser_2018_dp4}. We then modeled the dipole-mode spectrum with the asymptotic framework for coupled p-g mixed modes in the Jeffreys-Wentzel-Kramers-Brillouin approximation \citep{Shibahashi_1979_modal,Unno_1989_book,Gough_2007_jwkb}, from which we obtain estimates of the spin inclination, \ispin{}, as detailed below. 

The dipole-mode spectrum is described by a sum of Lorentzian profiles:
\begin{equation}\label{eq:model}
M(\nu) = 1 + \sum_{m=-1}^{1}\sum_{k}\frac{\mathcal{E}_m H_k}{1+4(\nu-\nu_{k,m})^2/\Gamma_k^2},
\end{equation}
where $\nu_{k,m}$ is the frequency of component $m$ of the $k$th dipole mixed mode. These frequencies are the solutions of the following asymptotic relation \citep{Mosser_2015_period,Ong_2023_mix2}:
\begin{equation}\label{eq:asymp}
\tan \Theta_p(\nu) \tan \Theta_g(\nu) = q,
\end{equation}
where
\begin{equation}
\Theta_p (\nu) = \frac{\pi}{\Dnu}\,(\nu-\nu_p)
\end{equation}
and
\begin{equation}
\Theta_g (\nu) = \frac{\pi}{\Delta\Pi_1}\left(\frac{1}{\nu_{g,m}}-\frac{1}{\nu}\right).
\end{equation}
Here $q$, \Dnu{}, \DPi{1} are the coupling factor, the p-mode large separation, and the g-mode period spacing. The nearest pure dipole p-mode frequency is $\nu_p$, set to displace $(\frac{1}{2} + d_{01})\Delta\nu$ away from the radial mode frequency, which we have obtained during the radial-mode fitting. The pure g-mode frequency is $\nu_{g,m}$. For the $m=0$ components, these are equally spaced in period with radial order $n_g$ and with a phase offset $\epsilon_g$. Rotation lifts the degeneracy with $m$ (the azimuthal degree) and introduces a symmetric splitting around $m=0$ with a separation of $\delta\nu_{\rm rot} = \Omega_{\rm core}/4\pi$, which is half the core rotation rate \citep{Goupil_2013_am}. In addition, small magnetic perturbations can shift the splittings asymmetrically by an amount of $\delta\nu_{{\rm mag}, m}$, so that the pure g-mode frequencies become
\begin{equation}
    \nu_{g,m} = \left[\DPi{1} (n_g + \epsilon_g)\right]^{-1} + m\delta\nu_{\rm rot} + \delta\nu_{{\rm mag}, m}.
\end{equation}
The magnetic shift follows the small-scale field approximation \citep{Lig_2022_bfield, Hatt_2024_bfield} and takes the form of 
\begin{equation}
    \delta\nu_{{\rm mag}, m=0} = (1-a)\delta\nu_{\rm mag} (\numax/\nu)^3,
\end{equation}
\begin{equation}
    \delta\nu_{{\rm mag}, m=\pm 1} = (1+a/2)\delta\nu_{\rm mag} (\numax/\nu)^3,
\end{equation}
where $a$ is a single free parameter that depends on the field topology and $\delta\nu_{{\rm mag}}$ is another free parameter that depends on the average radial field strength near hydrogen-burning shell.

The observed dipole modes are mixed modes.  The mixing fraction of g-mode character in each mixed mode at frequency $\nu_{k,m}$ is given by
\begin{equation}
\zeta_{k,m} = \left[1+\frac{\Delta\Pi_1}{\Delta\nu}\,\frac{\nu^2}{q\cos^2\Theta_p(\nu_{k,m}) + \frac{1}{q}\sin^2\Theta_p(\nu_{k,m})}\right]^{-1}.
\end{equation}
We then parameterize the mode linewidth as
\begin{equation}
    \Gamma_{k,m}=\Gamma_0(1-\zeta_{k,m})+\delta f+\sigma_{\rm jit},
\end{equation}
where $\Gamma_0$ is the intrinsic linewidth of a pure p mode, $\delta f$ is the formal frequency resolution, included to account for unresolved modes, and $\sigma_{\rm jit}$ captures any additional deviations from the standard linewidth scaling.
Similarly we model the mode height as
\begin{equation}
    H_{k,m} = H_0\exp\left[-\frac{(\nu_{k,m}-\numax)^2}{2\sigma_{\rm env}^2}\right]\frac{\Gamma_0(1-\zeta_{k,m})}{\Gamma_{k,m}},
\end{equation}
where \numax{} is the frequency of maximum power, $H_0$ is the intrinsic height of a pure p mode at \numax{}, and the oscillation power excess is described by a Gaussian envelope with a standard deviation of $\sigma_{\rm env}=0.66\,\numax^{0.88}/2.355$ \citep{Mosser_2012_amplitude}.

The stellar spin inclination is inferred from the relative heights of the rotationally split components of dipole mixed modes. The inclination-dependent visibility factors for the $m=0$ and $m=\pm1$ components are given by
\begin{equation}
    \mathcal{E}_{m=0} = \cos^2 \ispin, \quad 
    \mathcal{E}_{m=\pm1} = \frac{1}{2}\sin^2 \ispin,
\end{equation} 
respectively \citep{Gizon_2003_determine}. 

We maximized the likelihood of the observed power spectrum, $O(\nu)$, assuming that the power in each critically sampled frequency bin, indexed by $j$, follows a $\chi^2$ distribution with two degrees of freedom \citep{Anderson_1990_solar}. The corresponding log-likelihood is
\begin{equation}\label{eq:chi2}
\ln\mathcal{L} = -\sum_j\left[\ln M(\nu_j)+\frac{O(\nu_j)}{M(\nu_j)}\right].
\end{equation}
The free parameters of the model are $\Delta\Pi_1$, $\varepsilon_g$, $q$, $d_{01}$, $\delta\nu_{\rm rot}$, $H_0$, $\Gamma_0$, $\cos^2\ispin$, and $\sigma_{\rm jit}$. For the 15 stars in our sample that exhibit significant magnetically induced asymmetries in their frequency splittings, we adopted the magnetic model, which includes two additional free parameters, $\delta\nu_{\rm mag}$ and $a$.

To obtain the posterior on $u=\cos\ispin$, we sampled 41 uniformly spaced values of $u$, re-optimized all other model parameters at each fixed value of $u$, and calculated the likelihood $\mathcal{L}(u)$. 
Adopting an isotropic prior on the stellar spin, $p_{\rm prior}(u)=1$ for $u\in[0,1]$, we used the normalized likelihood as an approximation to the posterior probability $p_{\rm post}(u)$.

We applied the following selection criteria on the asteroseismic data:
\begin{enumerate}
    \item We kept first-ascent red-giant branch stars only, classified by their period spacing and \numax{}. 
    \item We kept stars with a successful mixed-mode fit, a measured rotational splitting and no quality flag, such as from an alias in \DPi{1}, an alias in the splitting, no detected period-spacing pattern, a parameter at the edge of its range, or low S/N.
    \item We kept stars that show likelihood-dominated posteriors on the inclination. We quantified the deviation of the inclination posterior $p_{\rm post}(u)$ from the isotropic prior $p_{\rm prior}$ using the diagnostic $D = \int_0^1 |p_{\rm post}(u) - p_{\rm prior}(u)|\,{\rm d}u$, where $u = \cos \ispin$, and we kept stars with $D>0.05$.
\end{enumerate}

This yielded 254 first-ascent RGB stars. Table~\ref{tab:sample} lists the stellar properties and their inclination measurements. Figure~\ref{fig:inc} shows the distributions of \ispin{} and \iorb{} for our sample. The deficit at small \ispin{} arises from an asteroseismic detection bias: the visibility of the rotationally split $m=\pm1$ components decreases toward low \ispin{}, making reliable inclination measurements difficult. Because asteroseismic measurements cannot distinguish between spin inclinations of $\ispin$ and $180^\circ-\ispin$, we restricted the sampling of \ispin{} to the range $0^\circ$--$90^\circ$. For consistency, we also folded \iorb{} from the original range of $0^\circ$--$180^\circ$ onto $0^\circ$--$90^\circ$. We conclude from Figure~\ref{fig:inc} that the spin and orbit inclinations are isotropic, and that most are aligned. We now discuss the alignment in more detail.

\subsection{Measuring alignment}

For a star with given spin and orbital inclinations, we quantify the degree of alignment between its spin and orbital axes. Under the aligned hypothesis, the spin inclination \ispin{} is expected to coincide with the orbital inclination \iorb{}. We computed the Bayesian evidence for this hypothesis, by integrating the likelihood of oscillation spectrum $\mathcal{L}(u)$, where $u = \cos \ispin$, multiplied by the prior expected from the orbital inclination,
\begin{equation}
Z_{\rm aligned} = \int_0^1 \mathcal{L}(u) \, \mathcal{N}(\ispin - \iorb, \sigma_{\iorb}^2 + \tau^2)\,{\rm d}u.
\end{equation}
Here $\mathcal{N}$ denotes a normal distribution, $\sigma_{\iorb}$ is the uncertainty of $\iorb$ reported in Gaia DR4, and $\tau$ accounts for additional broadening of the alignment prior. We adopted $\tau = 3^\circ$.  

We also computed the Bayesian evidence for the random-orientation hypothesis, where the spin axis is isotropically distributed such that $p(u) = 1$:
\begin{equation}
Z_{\rm random} = \int_0^1 \mathcal{L}(u) \, {\rm d}u.
\end{equation}
The Bayes factor, $B = Z_{\rm aligned} / Z_{\rm random}$, quantifies the relative support for the aligned hypothesis over the random-orientation hypothesis. We classified stars with $B>1$ as probably aligned, and those with $B<1$ as probably misaligned. 

For our sample of stars, we also inferred the alignment fraction using a mixture model, where a fraction $f$ of the stars follows the aligned distribution and the remaining fraction $1-f$ follows the isotropic distribution. The likelihood of $f$ is thus given by
\begin{equation}
    \mathcal{L} = \prod_{j} \left[ f Z_{\rm aligned} + (1-f) Z_{\rm random} \right].
\end{equation}
where $j$ indexes the stars in the sample. We adopted a uniform prior on $f$ over $[0,1]$ and report the median of its posterior distribution as the inferred alignment fraction, with the uncertainty computed from the 16th and 84th percentiles.

\begin{figure*}
\centering
\includegraphics[width=\textwidth]{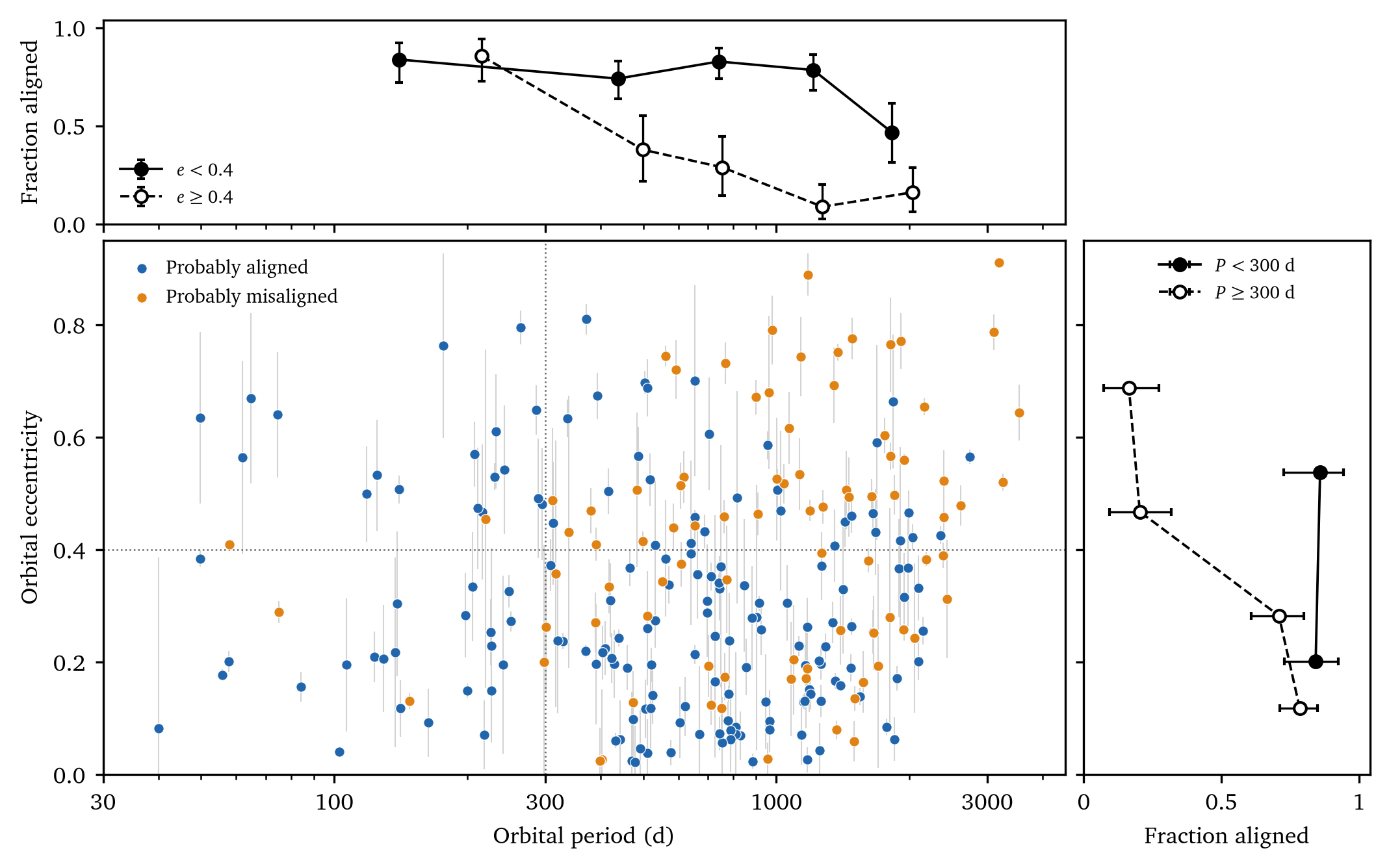} 
\caption{Orbital eccentricity vs.\ orbital period for systems classified as probably aligned and probably misaligned, based on \dinc{}. The top panel shows the aligned fraction as a function of orbital period in two eccentricity bins, and the right panel shows it as a function of eccentricity in two orbital period bins. }
\label{fig:pops}
\end{figure*}

\begin{figure*}
\centering
\includegraphics[width=\textwidth]{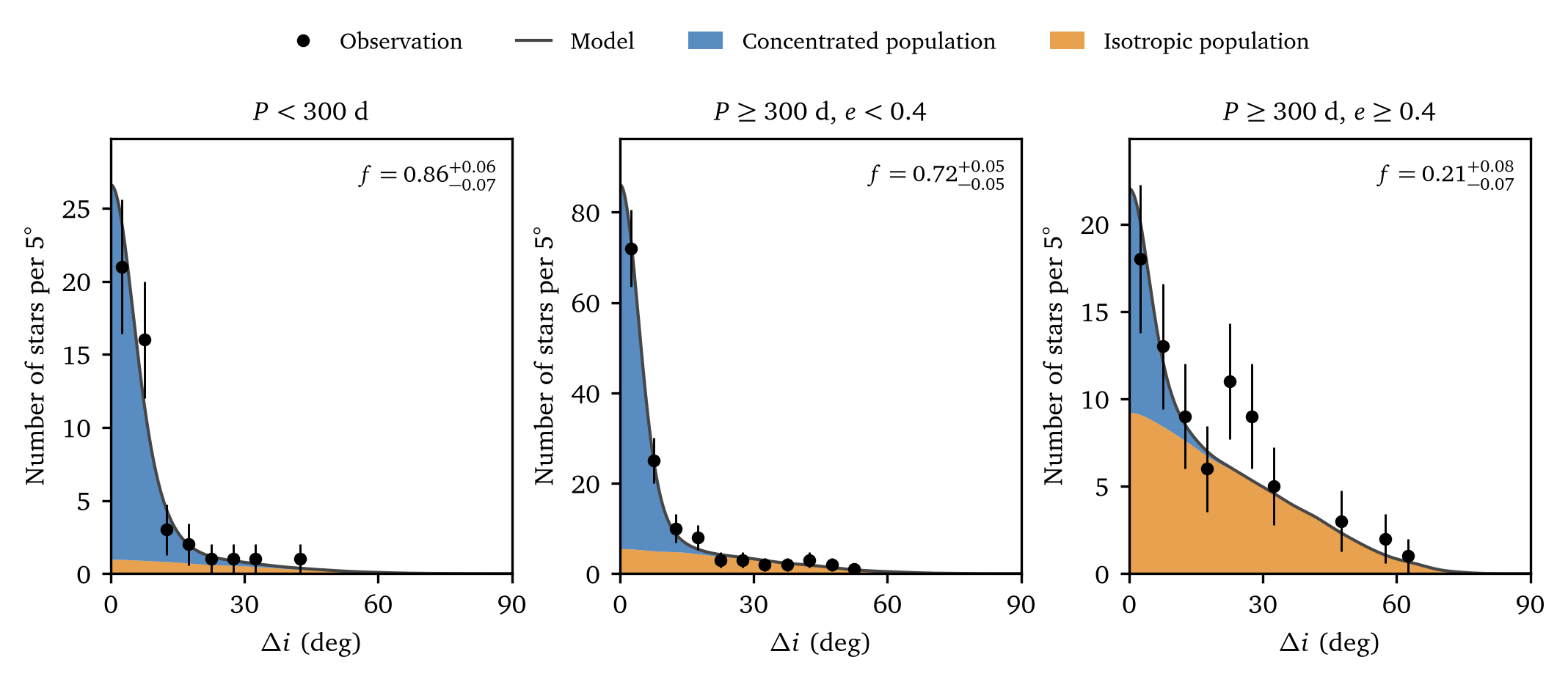}
\caption{Distribution of \dinc{} in three groups, showing the observed distribution and the mixture model including a concentrated population and an isotropic population. }
\label{fig:di}
\end{figure*}

\section{Dependency of spin-orbit alignment on eccentricity and orbital period}\label{sec:fraction}

Figure~\ref{fig:pops} shows our sample in the eccentricity-orbital-period plane. The aligned and misaligned systems appear to preferentially occupy different regions of this parameter space. In particular, the alignment fraction decreases for higher eccentricity systems. This trend is consistent with previous studies of main-sequence binaries based on statistical inferences from \vsini{} measurements. For example, \citet{Smith_2024_binaries} found that about $75\%$ A-type binaries with separations of 0.5--5\,au are aligned, with little evidence for alignment among systems with $e>0.4$. A similar eccentricity dependence was found for F-type binaries by \citet{Marcussen_2024_banana}. Our star-by-star measurements of spin inclinations show that this trend persists into the post-main-sequence phase, among the evolutionary descendants of these A- and F-type stars.

Our data also reveal a dependence of spin--orbit alignment on orbital period. At shorter orbital periods ($P_{\rm orb}<300$\,d), systems are preferentially aligned regardless of their eccentricities. At longer orbital periods ($P_{\rm orb}>300$\,d), however, systems with lower eccentricities ($e<0.4$) are more likely to be aligned, whereas those with higher eccentricities ($e>0.4$) are more likely to be misaligned. To our knowledge, the eccentricity dependence of spin--orbit alignment has not previously been examined at fixed orbital periods.

Similar trends have been reported for substellar companions. For example, \citet{Biddle_2026_cold} inferred a misalignment fraction of $28\%\pm6\%$ from a sample of 17 cold Jupiters and brown dwarfs, increasing to $37\%\pm7\%$ for companions on more eccentric orbits ($e>0.15$). \citet{Bowler_2023_rotation} reported a misalignment fraction of $52\%\pm11\%$ and found that the obliquity distribution of substellar companions on wide orbits (10--250\,au) is consistent with a mixture of aligned and isotropic distributions. In contrast, warm Jupiters on shorter-period orbits are predominantly aligned \citep{Wangxy_2024_warm,Espinozaretamal_2025_warm,Vowell_2026_hip33609}. Therefore the dependence of spin--orbit alignment on orbital properties may extend across a broad range of companion masses.

We examined the mass-ratios of the aligned and misaligned systems and found no apparent differences. We also divided the sample at a stellar mass of 1.4\,\Msun{}, corresponding to the Kraft break on the main sequence, and found no clear difference in the alignment fraction between the two groups.

The observed dependence of spin--orbit alignment on eccentricity and orbital period suggests the presence of two distinct populations. We refer to one as the concentrated population, characterized by the preferential alignment of spin and orbital axes. These systems span the full range of orbital periods considered here and are mainly associated with lower eccentricities. We refer to the second population as the isotropic population, characterized by unrelated spin and orbital axes. These systems are preferentially found at longer orbital periods and higher eccentricities.
To show this clearly, we divided the sample into bins of eccentricity and orbital period \Porb{} and fitted the distribution of \dinc{} with a two-component mixture model, consisting of a concentrated component and an isotropic component. As shown in Figure~\ref{fig:di}, this mixture model provides a good description of the observed distributions.

\section{Discussion}

\subsection{Origin of the two populations}

The concentrated and isotropic populations may originate from two distinct binary formation channels. If a binary forms through gravitational instability in a common protostellar disk, the stellar spin axes and the orbital axis are expected to be preferentially aligned with the angular momentum axis of the disk. This is supported by hydrodynamical simulations of star formation, in which binaries with separations below 30--100\,au generally exhibit spin--orbit alignment \citep{Bate_2012_cluster, Bate_2014_opacity, Bate_2018_disks}. Since disk fragmentation typically occurs at separations larger than those of the binaries in our sample, these systems presumably underwent inward migration \citep{Tokovinin_2020_disk}, during which interactions with the surrounding gas may help preserve spin--orbit alignment. Meanwhile, the orbital eccentricity may either be damped towards zero or evolve towards an equilibrium value near $e\approx0.4$ \citep{Zrake_2021_eccentricity, DOrazio_2021_eccentricity,Siwek_2023_eccentricity}. These properties are consistent with those of the concentrated population identified in our sample.

In contrast, binaries formed through the gravitational fragmentation of turbulent molecular cloud cores are expected to have largely uncorrelated spin and orbital orientations, with typical initial separations of hundreds to thousands of au \citep{Offner_2016_spins, Lee_2019_fragmentation, Offner_2023_ppvii}. These systems may subsequently migrate inwards while retaining their spin--orbit misalignment \citep{Offner_2016_spins, Lee_2019_fragmentation}, and maintain or develop high eccentricities through dynamical friction \citep{Smith_2024_binaries}. This formation channel is consistent with the preferentially wider and more eccentric orbits of the isotropic population in our sample.

\begin{figure}
\centering
\includegraphics[width=\columnwidth]{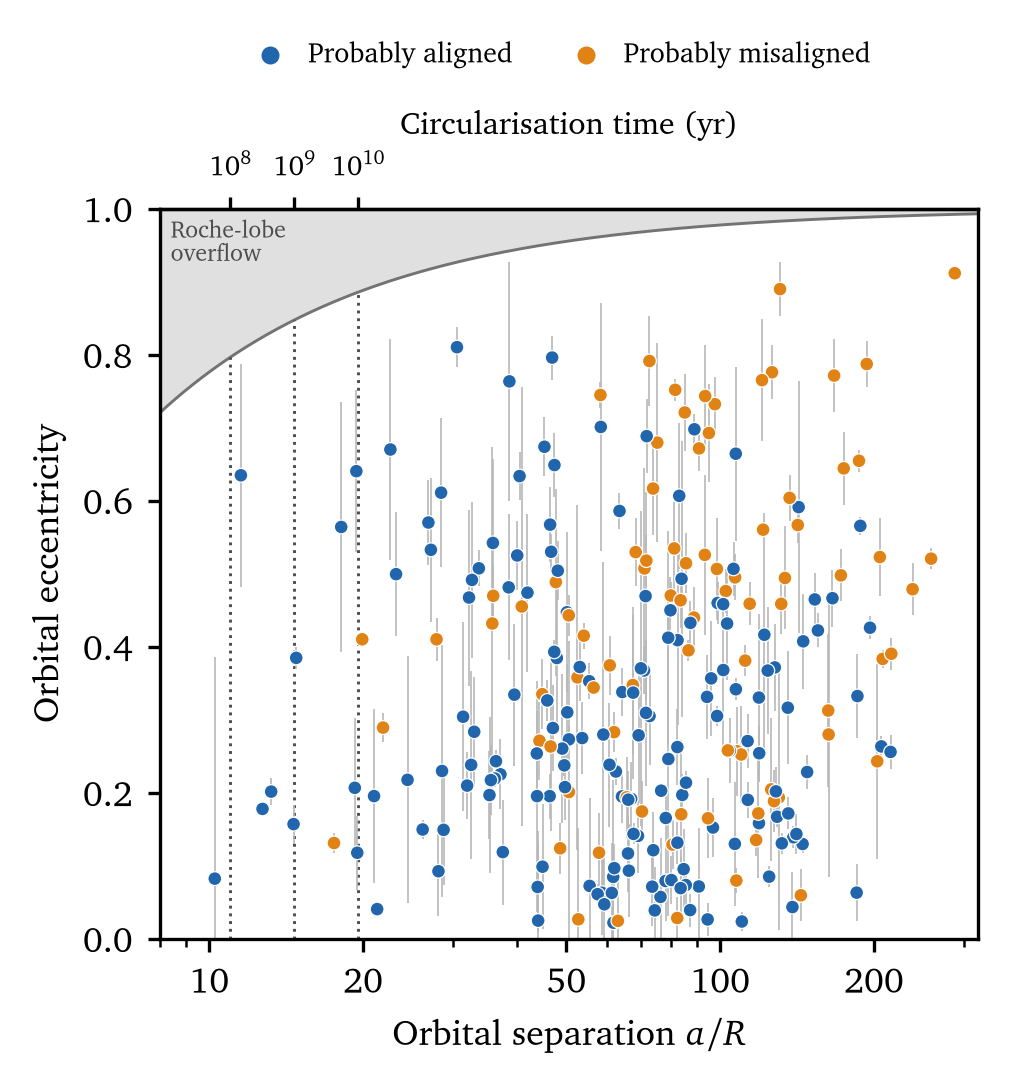}
\caption{Orbital eccentricity as a function of the ratio between orbital separation and stellar radius. The grey shaded region indicates the range of orbits where the star would overflow its Roche lobe at periastron. The top axis shows the estimated circularisation timescales as a response of equilibrium tides damping in the stellar convection zone, for the case when $M=1\,\Msun$ and $L=5\,\Lsun{}$. }
\label{fig:eccar}
\end{figure}

\begin{figure}
\centering
\includegraphics[width=\columnwidth]{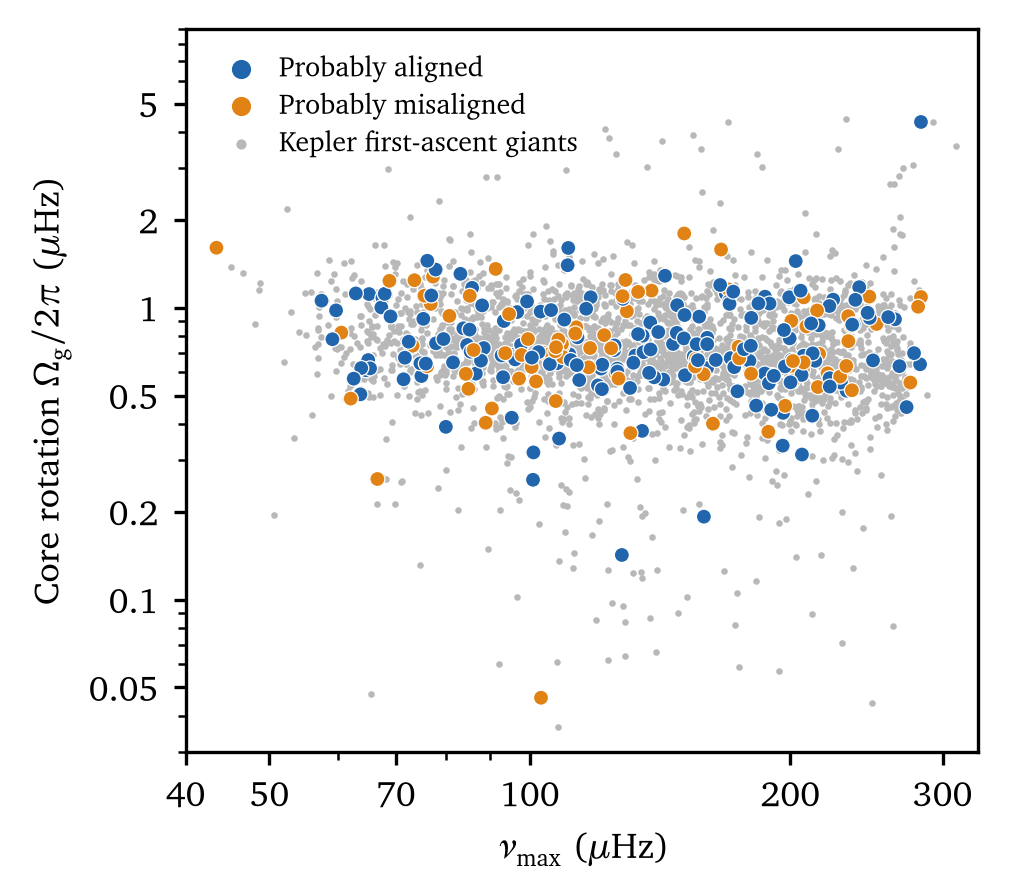}
\caption{Core rotation rate $\Omega_{\rm g}/2\pi$ vs \numax{}.}
\label{fig:corenumax}
\end{figure}

\subsection{The role of tides in close binaries}\label{subsec:tides}

Tidal interactions in close binaries can circularise the orbit and synchronise stellar rotation. However, both effects appear unlikely to be significant in our sample. We can estimate the circularisation timescale due to equilibrium tides damped by turbulent convection in the stellar envelope as \citep{Zahn_1977_tidal, Hut_1981_tidal, Rasio_1996_tidal, Hurley_2002_evolution} 
\begin{equation}
\frac{1}{t_{\rm circ}} = \frac{f_{\rm conv}}{\tau_{\rm conv}} \frac{M_{\rm env}}{M} q\,(1+q)\left(\frac{R}{a}\right)^{8},
\end{equation}
where $q=M_2/M_1$ is the mass ratio, $a$ is the semi-major axis, $f_{\rm conv}\approx 1$ accounts for the reduced efficiency of convective damping, and $\tau_{\rm conv}$ is the convective turnover timescale. 
For an order-of-magnitude estimate of the convective turnover timescale, we assume $M_{\rm env}\approx M$ and $R_{\rm env}\approx R$, such that
\begin{equation}
    \tau_{\rm conv} \approx 0.24 \left( M/ \Msun \right)^{1/3}
    \left( R/ \Rsun \right)^{2/3}
    \left( L/ \Lsun \right)^{-1/3},
\end{equation}
from \citet{Hurley_2002_evolution}.
For the case of $M=1\,\Msun$ and $L=5\,\Lsun{}$, the estimated circularisation timescales are shown on the top axis in  Figure~\ref{fig:eccar}. Even for the closest binaries in our sample, the inferred timescales are $10^8$--$10^{10}$\,yr, exceeding their typical evolutionary timescales on the RGB. 
We conclude that close binaries with low eccentricities are unlikely to have been circularised by tides.
% Tidal circularisation is therefore unlikely to account for the observed concentration of low-eccentricity binaries.

Tidal synchronisation of the envelope typically takes even longer, given the large moment of inertia of the convective envelope, and thus is also expected to be inefficient. Moreover, the core rotation rates of these red giants (10--30 days) do not differ systematically from those of the broader Kepler red giant population. This is shown in Figure~\ref{fig:corenumax}, which suggests that their core rotation primarily reflects internal angular momentum transport rather than tidal evolution.

\subsection{Alignment of red-giant cores}

An important distinction between our study and previous work is that our measurements probe the rotation of the stellar core (below the hydrogen-burning shell) rather than of the envelope or the star as a whole. Despite its more rapid rotation, the core of a red giant contains only a small fraction of the total stellar angular momentum owing to the large moment of inertia of the extended envelope. During post-main-sequence evolution, the core spins down substantially, indicating efficient angular momentum transport from the core to the envelope \citep{Cantiello_2014_am, Fuller_2019_slow}. If the core-spin--orbit alignment distribution observed in our sample reflects the same distribution previously found on the main sequence, which was based on stellar surface rotation, its preservation in the core rotation suggests that substantial core--envelope misalignment is uncommon in red giants. The dramatic internal redistribution of angular momentum does not significantly alter the orientation of the core spin axis. Occasional examples of core--envelope misalignment, as observed in Kepler-56 \citep{Ong_2025_misalign} and suggested for WASP-12 \citep{Zhangey_2026_wasp12}, may instead arise from external perturbations that modify the stellar angular momentum budget, such as tidal realignment or the engulfment of a companion \citep{Tokuno_2025_kep56}. Overall, we conclude that most red-giant cores keep their spin axis from formation.

\begin{figure}
\centering
\includegraphics[width=\columnwidth]{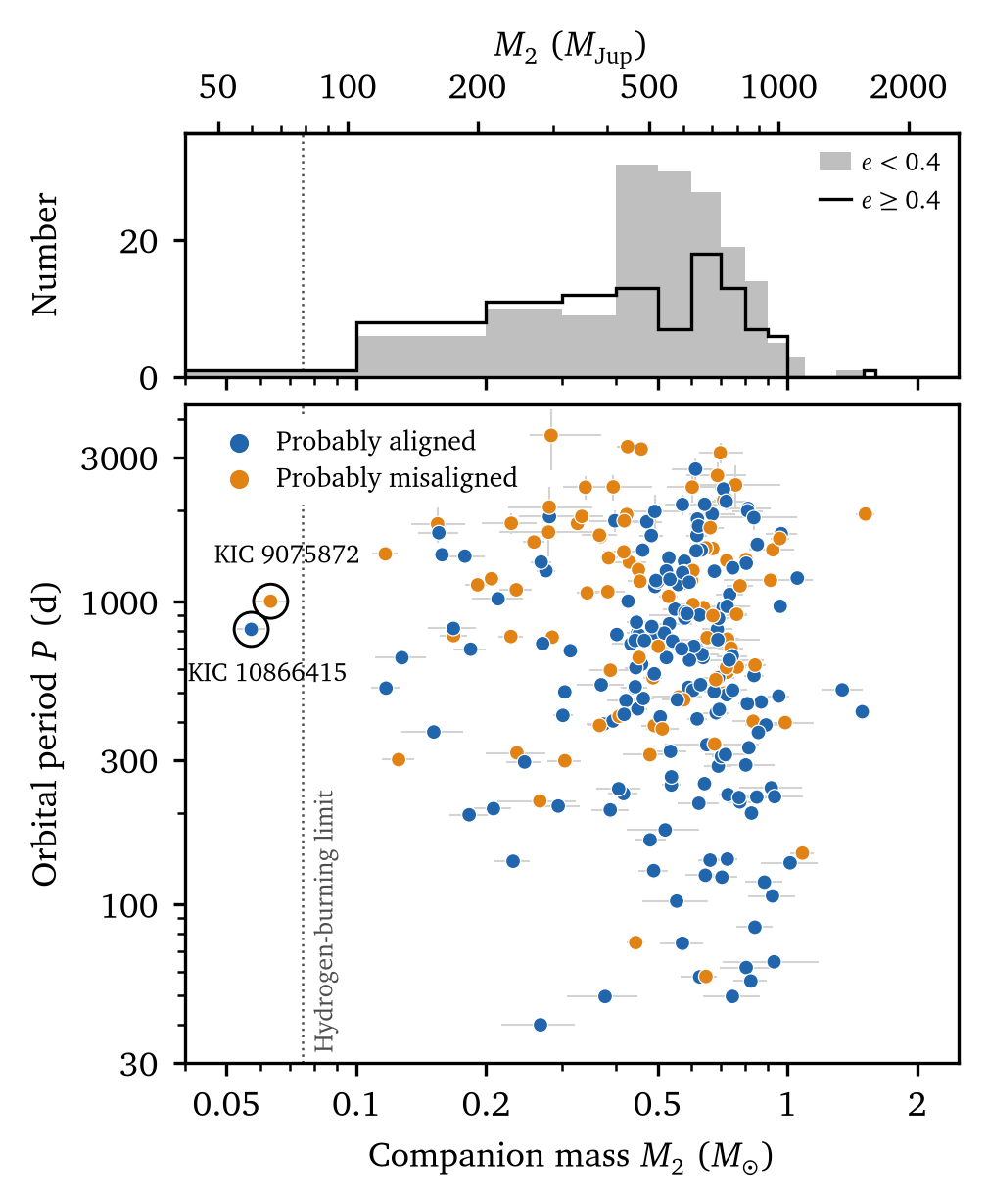}
\caption{Companion mass $M_2$ vs orbital period $P$. The top panel shows the distribution of $M_2$ in two eccentricity bins. Two substellar companions are highlighted.}
\label{fig:m2period}
\end{figure}

\subsection{The masses of companions}\label{subsec:companion}

We can infer the companion masses $M_2$ using the asteroseismic mass of the primaries and the mass functions measured by Gaia DR4, assuming negligible flux contributions from the companions. The host star mass can be estimated using the standard asteroseismic scaling relation \citep{Stello_2008_wire,Kallinger_2010_kepler}, combined with \Teff{} from APOGEE DR17 \citep{Abdurrouf_2022_dr17}, LAMOST \citep{Cui_2012_lamost}, \Gaia{} XP spectra \citep{Andrae_2023_xgboost} or \citet{Berger_2020_gaia}, and the correction factor calibrated by \citet{Liyg_2023_surface}. We found the inferred companion masses to range from 0.06 to 1.5\,\Msun{}. This is shown in Figure~\ref{fig:m2period}, where orbital period is plotted on the vertical axis.

We identify two brown dwarf candidates with inferred masses below the hydrogen-burning limit of about 0.075\,\Msun{} \citep{Chabrier_2000_lowmass}. These are KIC~10866415 and KIC~9075872, with inferred companion masses of $62\pm5$\,\Mjup{} and $69\pm7$\,\Mjup{}, respectively. Both have orbital separations around 2\,au, placing them in the brown-dwarf desert of solar-type stars \citep{Grether_2006_desert}.
KIC~10866415 has a near-circular orbit ($P=810$\,d, $e=0.08$), with spin and orbital inclinations agreeing within $1^\circ$. KIC~9075872 has an eccentric orbit ($P=1004$\,d, $e=0.53$), with an inclination difference of $14^\circ$, suggesting mild spin–orbit misalignment.

For most systems, the mass alone cannot distinguish between the companion being a main-sequence star, a stripped star, or a compact object. However, the companion mass distribution of the low-eccentricity binaries ($e<0.4$) shows a clear excess around 0.5\,\Msun{} (upper panel of Figure~\ref{fig:m2period}), consistent with a population of white dwarf companions. A similar population of white dwarf companions to main-sequence stars was identified in Gaia DR3 \citep{Shahaf_2024_triage}. This suggests some of these systems may have undergone binary interactions, such as stable Roche-lobe overflow or common-envelope evolution \citep{Han_2020_binary}. Asteroseismic observables and chemical abundances can provide diagnostics for identifying such signatures, which we now discuss.

\subsection{Post-interaction binaries}\label{subsec:mergers}

\begin{figure}
\centering
\includegraphics[width=\columnwidth]{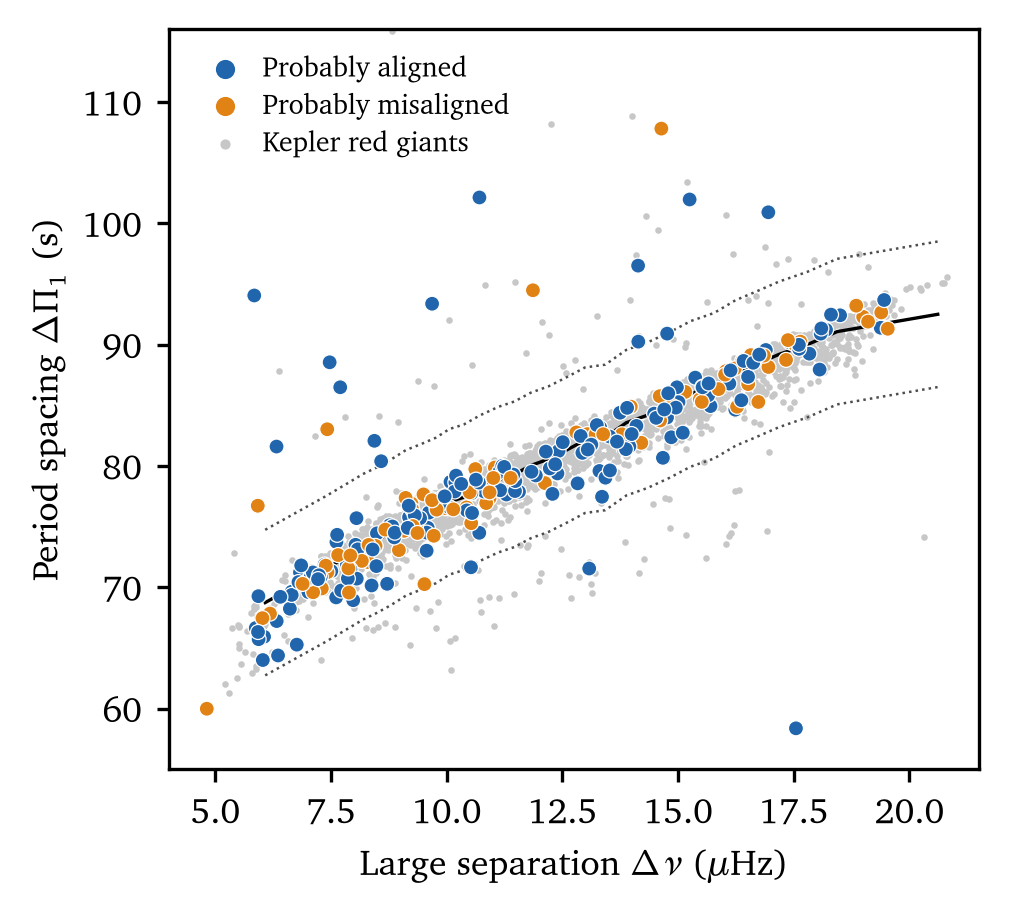}
\includegraphics[width=\columnwidth]{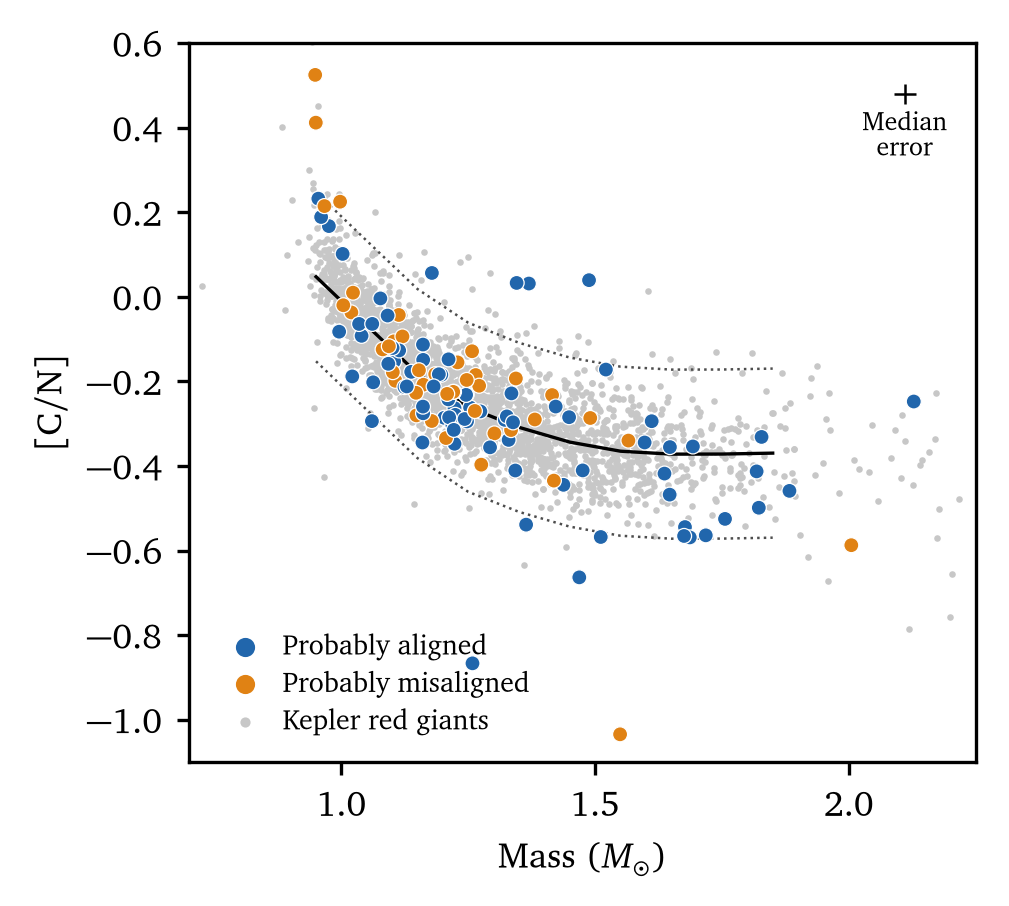}
\caption{Top: gravity-mode period spacing \DPi{1} vs. pressure-mode large separation \Dnu{}. Bottom: [C/N] vs. stellar mass. The stars outside the dashed lines may be results of binary interactions.}
\label{fig:interaction}
\end{figure}

Binary interactions, such as mass transfer and mergers, can alter stellar structure and cause stars to deviate from the evolutionary sequences expected for single stars \citep[e.g.,][]{Liyg_2022_stripped}. On the RGB, stars are expected to follow a tight sequence in the \DPi{1}--\Dnu{} plane, reflecting the narrow range of stellar core masses imposed by electron degeneracy \citep{Rui_2021_mergers,Deheuvels_2022_degeneracy}. Additionally, RGB stars are expected to follow a well-defined [C/N]--mass relation, arising from the mass-dependent dredge-up of nuclear-processed material through efficient convective mixing \citep{Salaris_2015_cn,Roberts_2024_cn}. As shown in Figure~\ref{fig:interaction}, our sample contains some stars that lie off these sequences.

We see tentative evidence that the stars deviating from these sequences have systematically higher alignment fractions than those following them: $0.85\pm0.10$ vs. $0.57\pm0.04$ for the \DPi{1}--\Dnu{} relation, and $0.81\pm0.15$ vs $0.57\pm0.06$ for the [C/N]--mass relation. These results suggest that binary interactions may promote spin-orbit alignment, potentially through angular momentum redistribution associated with mass transfer and accretion discs. % \note{check mergers if they have different orbital periods. }
% Therefore we observe the same pattern: stars that have gone through binary interactions tend to have higher stellar spin-orbit alignment as well as low eccentricity. \note{comment on processes that lead to this.}

\section{Conclusions}\label{sec:conclusions}

We have combined stellar inclinations, measured using g-mode asteroseismology, with orbital inclinations from Gaia DR4 to investigate spin--orbit alignment in \nstars{} Kepler red giants in binaries with separations of 0.3--5\,au. 
We find that binaries with orbital periods below 300~d are predominantly aligned, whereas longer-period binaries exhibit a clear dependence of spin-orbit alignment on orbital eccentricity: systems with low eccentricities ($e<0.4$) are predominantly aligned, and those with higher eccentricities tend to be misaligned. Tidal interactions are not able to account for the preferential alignment of short-period binaries. The eccentricity dependence is consistent with previous statistical findings for A- and F-type stars based on \vsini{} measurements, and we reveal an additional dependence of stellar obliquity on orbital period. Our findings also rely on individual evolved RGB stars and the orientation of stellar cores rather than stellar surfaces.

Our results support the existence of two distinct populations corresponding to two binary formation pathways: fragmentation of a common protostellar disc preferentially produces aligned, low-eccentricity systems, whereas fragmentation of molecular cloud cores may give rise to misaligned, eccentric systems. Our work represents the higher companion mass regime of their work of \citep{Biddle_2026_cold}, who found a similar eccentricity dependence for brown dwarfs and cold Jupiters, although the underlying physical mechanisms could differ.
Finally, our findings suggest that the spin orientations of red giant cores largely retain a memory of their primordial orientations, despite substantial structural evolution and internal angular momentum redistribution.

\section*{Acknowledgements}
Y.L. acknowledges the Beatrice Watson Parrent Fellowship and support from the National Aeronautics and Space Administration (80NSSC25K7904).
D.H. acknowledges support from the National Aeronautics and Space Administration (80NSSC25K0177) and NASA’S Interdisciplinary Consortia for Astrobiology Research (NNH19ZDA001N-ICAR) under award number 19-ICAR19 2-0041. 
T.R.B. acknowledges support from the Australian Research Council (FL220100117).
This work has made use of data from the European Space Agency mission \Gaia{} (\url{https://www.cosmos.esa.int/gaia}), processed by the \Gaia{} Data Processing and Analysis Consortium. 
Y.L. made extensive use of generative AI (GAI) tools in the research and writing process. The following tasks were delegated to GAI tools under full human supervision: code generation, code optimization, process automation, creation of algorithms for data analysis, data curation and organization, visualization, proofreading and editing. The GAI tool used was Claude Opus 5.5 and Fable 5.2. Because the implementation relied heavily on agentic tools, we have archived all critical elements including analysis pipeline and data products underlying this work in a public repository\footnote{https://github.com/parallelpro/gaia-dr4-spin-orbit}. 
% Declaration submitted by: Yaguang Li

\section*{Software}
The mode fits were made with \textsc{soloist}\footnote{https://github.com/parallelpro/soloist}. This work also made use of \textsc{pandas} \citep{pandas}, \textsc{Numpy} \citep{numpy}, \textsc{Scipy} \citep{scipy}, \textsc{Matplotlib} \citep{matplotlib}.

%%%%%%%%%%%%%%%%%%%%%%%%%%%%%%%%%%%%%%%%%%%%%%%%%%

%%%%%%%%%%%%%%%%%%%% REFERENCES %%%%%%%%%%%%%%%%%%

% Add references to references/astrobib_keys.txt and run references/build_astrobib.py (see its docstring).
% references/pending_spin_orbit.bib is TEMPORARY: it holds the one reference that ADS had not indexed on 5 December 2026
% (Gaia Collaboration, DR4 summary paper). See the note at the top of that file.

\bibliography{references/astrobib_ads,references/astrobib_custom}{}
\bibliographystyle{aasjournal-compact}

\input{tables/table_systems}

%%%%%%%%%%%%%%%%%%%%%%%%%%%%%%%%%%%%%%%%%%%%%%%%%%

%%%%%%%%%%%%%%%%% APPENDICES %%%%%%%%%%%%%%%%%%%%%

\end{CJK}
\end{document}

%% file: definitions.tex
\usepackage[multidot]{grffile}

\usepackage[utf8]{inputenc}
\usepackage[T1]{fontenc}
\usepackage{ae,aecompl}

\DeclareRobustCommand{\VAN}[3]{#2}
\let\VANthebibliography\thebibliography
\def\thebibliography{\DeclareRobustCommand{\VAN}[3]{##3}\VANthebibliography}

\usepackage{graphicx}
\usepackage{amsmath}
\usepackage{amssymb}

\usepackage{comment}
\usepackage{color}
\usepackage{booktabs}
\usepackage{tabularx}
\usepackage{threeparttable}

\usepackage{physics}

\newcommand{\mmode}[1]{\ifmmode{#1}\else{$#1$}\fi}

\newcommand{\Gaia}[0]{Gaia}
\newcommand{\Teff}[0]{\mmode{T_\text{eff}}}

\newcommand{\Rsun}[0]{\mmode{\text{R}_{\odot}}}
\newcommand{\Msun}[0]{\mmode{\text{M}_{\odot}}}
\newcommand{\Lsun}[0]{\mmode{\text{L}_{\odot}}}

\newcommand{\Mjup}[0]{\mmode{\text{M}_{\rm Jup}}}

\newcommand{\vsini}[0]{\mmode{v \sin i}}

\newcommand{\Dnu}[0]{\mmode{\Delta\nu}}

\newcommand{\numax}[0]{\mmode{\nu_\text{max}}}

\newcommand{\DPi}[1]{\mmode{\Delta\Pi_{#1}}}

\newcommand{\muHz}[0]{\mmode{\mu{\rm Hz}}}

\newcommand{\ispin}[0]{\mmode{i_{\star}}}
\newcommand{\iorb}[0]{\mmode{i_{\rm o}}}
\newcommand{\dinc}[0]{\mmode{\Delta i}}
\newcommand{\Porb}[0]{\mmode{P_{\rm orb}}}

\newcommand{\cyan}[1]{\textcolor{cyan} }

\definecolor{claudecolor}{RGB}{190, 90, 0}

\usepackage{ulem}
\definecolor{meridithgreen}{RGB}{0, 140, 0}

\usepackage{CJKutf8}

\makeatletter
\newcommand\thefontsize[1]{{#1 The current font size is: \f@size pt\par}}
\makeatother

%% file: tables/table_systems.tex
\begin{longrotatetable}
\begin{deluxetable*}{rcccccccrrcccrcrcl}
\tabletypesize{\scriptsize}
\setlength{\tabcolsep}{2.9pt}
\tablecaption{Stellar parameters of the sample used in this work.\label{tab:sample}}
\tablehead{\colhead{KIC} & \colhead{Sol.} & \colhead{$\Porb$} & \colhead{$e$} & \colhead{$\iorb$} & \colhead{$\ispin$} & \colhead{$\dinc$} & \colhead{$\ln B$} & \colhead{$\numax$} & \colhead{$\Dnu$} & \colhead{$\DPi{1}$} & \colhead{$\delta\nu_{\rm rot}$} & \colhead{$M$} & \colhead{$R$} & \colhead{$M_2$} & \colhead{$a/R$} & \colhead{[C/N]} & \colhead{Note} \\ \colhead{} & \colhead{} & \colhead{(d)} & \colhead{} & \colhead{(deg)} & \colhead{(deg)} & \colhead{(deg)} & \colhead{} & \colhead{(\muHz)} & \colhead{(\muHz)} & \colhead{(s)} & \colhead{(\muHz)} & \colhead{(\Msun)} & \colhead{(\Rsun)} & \colhead{(\Msun)} & \colhead{} & \colhead{(dex)} & \colhead{}}
\startdata
1026326 & A & $532\pm2$ & $0.27\pm0.05$ & $54.7\pm2.4$ & $51.2^{+1.7}_{-1.7}$ & $3.7^{+2.8}_{-2.4}$ & $+1.6$ & $95.5$ & $8.87$ & $74.11\pm0.01$ & $0.339\pm0.001$ & $1.09\pm0.03$ & $6.17$ & $0.63^{+0.04}_{-0.03}$ & $54$ & \nodata &  \\
1849462 & A & $313\pm1$ & $0.45\pm0.11$ & $79.8\pm3.2$ & $84.6^{+3.5}_{-3.4}$ & $5.1^{+4.1}_{-3.4}$ & $+1.1$ & $164.0$ & $13.24$ & $83.37\pm0.01$ & $0.331\pm0.001$ & $1.05\pm0.03$ & $4.67$ & $0.72^{+0.08}_{-0.08}$ & $50$ & \nodata &  \\
2437191 & A & $40.1\pm0.1$ & $0.08\pm0.30$ & $45.5\pm18.7$ & $49.9^{+2.7}_{-2.8}$ & $13.2^{+14.5}_{-9.1}$ & $+0.4$ & $133.4$ & $11.13$ & $79.49\pm0.04$ & $0.407\pm0.005$ & $1.12\pm0.03$ & $5.37$ & $0.27^{+0.05}_{-0.05}$ & $10$ & $-0.18\pm0.03$ & m \\
2442483 & AS & $390\pm1$ & $0.27\pm0.05$ & $81.5\pm2.3$ & $73.1^{+1.5}_{-1.4}$ & $8.4^{+2.7}_{-2.8}$ & $-0.4$ & $100.5$ & $9.25$ & $76.41\pm0.01$ & $0.313\pm0.001$ & $0.97\pm0.02$ & $5.75$ & $0.49^{+0.03}_{-0.03}$ & $44$ & $-0.04\pm0.03$ &  \\
2450318 & AS & $1395\pm4$ & $0.16\pm0.01$ & $85.3\pm0.3$ & $87.4^{+1.7}_{-2.2}$ & $2.2^{+1.6}_{-1.5}$ & $+1.8$ & $135.3$ & $11.56$ & $77.87\pm0.01$ & $0.352\pm0.001$ & $1.09\pm0.02$ & $5.18$ & $0.53^{+0.01}_{-0.01}$ & $119$ & $0.06\pm0.03$ & c \\
2584477 & A & $1438\pm58$ & $0.51\pm0.07$ & $58.0\pm2.6$ & $45.6^{+1.5}_{-1.5}$ & $12.4^{+3.0}_{-3.2}$ & $-2.2$ & $112.9$ & $9.78$ & $76.40\pm0.01$ & $0.408\pm0.001$ & $1.14\pm0.02$ & $5.87$ & $0.12^{+0.01}_{-0.01}$ & $99$ & $-0.33\pm0.02$ &  \\
2722473 & A & $1294\pm6$ & $0.23\pm0.02$ & $37.6\pm1.8$ & $34.6^{+2.7}_{-2.9}$ & $3.3^{+3.1}_{-2.3}$ & $+1.9$ & $206.3$ & $16.13$ & $87.88\pm0.01$ & $0.157\pm0.002$ & $1.04\pm0.03$ & $4.10$ & $0.75^{+0.03}_{-0.03}$ & $148$ & \nodata &  \\
2971380 & A & $129.4\pm0.2$ & $0.21\pm0.10$ & $41.8\pm6.6$ & $38.5^{+2.1}_{-2.1}$ & $5.3^{+5.5}_{-3.7}$ & $+1.5$ & $77.9$ & $7.92$ & $71.47\pm0.01$ & $0.378\pm0.001$ & $0.92\pm0.01$ & $6.27$ & $0.49^{+0.04}_{-0.04}$ & $19$ & $0.23\pm0.05$ &  \\
\enddata
\tablecomments{Sol.: \Gaia{} DR4 solution type, A (\texttt{Orbital}) or AS (\texttt{AstroSpectroSB1}). $\iorb$ is folded onto 0--$90^\circ$ from its original value from Gaia DR4. Note: m, magnetic model; p, more than 6\,s off the \DPi{1}--\Dnu{} sequence; c, more than 0.2\,dex off the [C/N]--mass relation (Figure~\ref{fig:interaction}). }
\end{deluxetable*}
\end{longrotatetable}